\documentclass[11pt]{article}
\usepackage[letterpaper,margin=1in]{geometry}
\usepackage{lmodern}
\usepackage[T1]{fontenc}
\usepackage{microtype}
\usepackage{setspace}
\usepackage{lidar_macros}
\usepackage{amsthm}
\usepackage{booktabs}
\usepackage{longtable}
\usepackage{tabularx}
\usepackage{array}
\usepackage{multirow}
\usepackage{graphicx}
\usepackage{subcaption}
\usepackage{algorithm}
\usepackage{algorithmic}
\usepackage{xcolor}
\usepackage{pifont}
\usepackage{url}
\usepackage[numbers,super,sort&compress]{natbib}
\usepackage{fancyhdr}
\usepackage[colorlinks=true,linkcolor=blue,citecolor=blue,urlcolor=blue]{hyperref}

\theoremstyle{plain}
\newtheorem{assumption}{Assumption}
\newtheorem{proposition}{Proposition}
\theoremstyle{definition}

\newtheorem{definition}{Definition}
\newtheorem{exa}{Example}

\title{Local inverse design by adaptive root-finding for simulation-based study planning}

\author{Tom Chen\thanks{Correspondence: Tom Chen, Department of Population Medicine, Harvard Medical School and Harvard Pilgrim Health Care Institute, Boston, Massachusetts, U.S.A. Email: tchen@hsph.harvard.edu. ORCID: 0000-0002-5301-5447.}\\[4pt]
\small Department of Population Medicine, Harvard Medical School and Harvard Pilgrim Health\\
\small Care Institute, Boston, Massachusetts, U.S.A.\\
\small Department of Biostatistics, Harvard T.H. Chan School of Public Health,\\
\small Boston, Massachusetts, U.S.A.}
\date{}

\begin{document}

\newcommand{\relActive}{2.06}
\newcommand{\relAvg}{2.11}
\newcommand{\relMlpwr}{2.54}
\newcommand{\relAdsasi}{2.81}
\newcommand{\relSpower}{4.38}
\newcommand{\mlpwrMddFailPct}{7.3}
\newcommand{\scenAllWins}{13}
\newcommand{\scenAllN}{13}
\newcommand{\canonMddWins}{71}
\newcommand{\canonMddN}{78}
\newcommand{\canonMddPct}{91.0}
\newcommand{\canonSsWins}{31}
\newcommand{\canonSsN}{78}
\newcommand{\canonSsPct}{39.7}
\newcommand{\canonPooledWins}{102}
\newcommand{\canonN}{156}
\newcommand{\activeBeatsSpower}{156}
\newcommand{\activeBeatsMlpwr}{119}
\newcommand{\ssShortMedianPct}{6.9}
\newcommand{\ssShortWithinTenPct}{70}

\newcommand{\genAssuranceLidar}{1.6}
\newcommand{\genAssuranceExt}{5.8}
\newcommand{\genFrontierQuadLidar}{5.1}
\newcommand{\genFrontierQuadExt}{4.0}
\newcommand{\genFrontierBilinLidar}{14.8}
\newcommand{\genFrontierBilinExt}{2.9}
\newcommand{\genExpPowerLidar}{2.8}
\newcommand{\genExpPowerExt}{3.0}
\newcommand{\genCompromiseLidar}{1.6}
\newcommand{\genCompromiseExt}{1.2}
\newcommand{\genCompromiseSpeedup}{31}

\newcommand{\appLidarSurvival}{2.1}
\newcommand{\appSchoenfeldN}{388}
\newcommand{\appSurvivalTruthN}{738}
\newcommand{\appUndersizeFactor}{1.9}
\newcommand{\appSchoenfeldPower}{64}
\newcommand{\appSchoenfeldNavg}{606}
\newcommand{\appUndersizeFactorAvg}{1.2}
\newcommand{\appLidarFrontier}{5.6}
\newcommand{\appMlpwrFrontier}{3.1}
\newcommand{\appFrontierFeasLidar}{0.48}
\newcommand{\appFrontierFeasMlpwr}{0.27}
\newcommand{\appFrontierSpeedup}{2}
\newcommand{\appLidarAssurance}{1.7}
\newcommand{\appAssuranceSpower}{5.8}
\newcommand{\appAssuranceAdsasi}{9.6}
\newcommand{\appAssuranceTruthN}{589}

\setstretch{1.08}
\maketitle
\thispagestyle{fancy}

\begin{abstract}
Simulation-based design is the standard recourse when analytic power formulas are intractable under complex clinical trial designs or correlated-data analyses. However, standard Monte
  Carlo approaches are computationally prohibitive, requiring large batch simulations across a grid of candidate designs. We propose local inverse design by adaptive root-finding (LIDAR).
  Rather than estimating power on a fixed design grid and subsequently inverting the power curve, LIDAR treats each simulated trial analysis as a single noisy realization of the targeted
  design parameter. The parameter value is updated recursively via a stochastic-approximation step, bypassing the need to stabilize empirical power estimates at any fixed configuration. We
  develop several sequential formulations; the primary variant, LIDAR-Active, integrates a local monotone logistic working model, Polyak–Ruppert averaging, and a sequentially $c$-optimal
  allocation rule. We apply this estimating-equation framework to six distinct design targets: the minimum detectable difference, required sample size, prediction-model assurance,
  cost-optimal frontiers, expected power, and compromise power. In simulation studies evaluating required sample size and detectable effects, LIDAR matches or exceeds the accuracy of three
  modern simulation-based design procedures at equivalent or lower median computational cost, while returning a usable estimate in every replicate. For the remaining four targets, which
  no existing planner jointly supports, our estimating-equation framework extends directly and yields accurate estimates. Finally, we illustrate the utility of the approach using published
  survival, cluster-randomized, and clinical-prediction-model designs where closed-form sample size calculations are either unavailable or misleading.

\vspace{0.5em}\noindent\textbf{Keywords:} minimum detectable difference; Monte Carlo simulation; recursive logistic regression; power analysis; sample size; stochastic approximation
\end{abstract}

\section{Introduction}

  Power and sample-size calculations are central to the design of biomedical studies. An investigator typically seeks to determine a specific design parameter, such as the minimum
  detectable difference (MDD) at a fixed sample size $n$, the required sample size $n$ for a specified effect, the clinical prediction model assurance (the smallest $n$ such that a
  validation metric exceeds a threshold with a prescribed probability), or a cost-optimal design configuration along a power boundary. In simple settings, asymptotic closed-form
  expressions suffice. Modern clinical trials do not generally admit closed-form solutions; these include cluster-randomized trials, stepped-wedge designs, longitudinal analyses with
  complex correlation structures, and designs incorporating adaptive decision rules or missing data. Consequently, simulation-based design has emerged as the most flexible alternative
  \citep{Green2016Simr,Lakens2021Superpower,Chalmers2020SimDesign}. While specialized methods exist for individual architectures, such as analytic power formulas for stepped-wedge designs
  \citep{ChenSW2020} or estimating equations for network-correlated data \citep{ChenNetGEE2025}, these approaches are highly design-specific and do not generalize across the broader
  spectrum of planning targets considered here.

  The conventional simulation approach evaluates empirical power over a fixed grid of candidate design configurations. At each point, an analyst simulates $m$ independent datasets,
  implements the planned analysis, and calculates the empirical rejection proportion. The design target is then recovered via bisection, interpolation, or a smoothed surrogate fit
  \citep{Zimmer2023Simulation,Chalmers2024Solving}. While reliable, this strategy is computationally inefficient. For instance, evaluating $m=500$ replicates across $10$ candidate effect
  sizes requires $5000$ complete simulations, the majority of which are executed far from the target power threshold. This burden becomes acute when each replicate demands an iterative
  model fit, such as a generalized linear mixed model or a generalized estimating equation (GEE).

  We leverage the key insight that each simulated analysis carries direct information about the target parameter. For a design variable $x$, let $R(x)\in\{0,1\}$ denote the indicator that the planned analysis
  rejects the null hypothesis when data are generated under configuration $x$. Then $R(x)\sim\operatorname{Bernoulli}\{\pi(x)\}$, where $\pi(x)$ is the simulation-induced power function, and
  the target value $x^\star$ satisfies $\pi(x^\star)=\gamma$ for a target power $\gamma\in(0,1)$. Because $\E[R(x)-\gamma]=\pi(x)-\gamma=h(x)$, each simulated trial analysis provides a
  single-replicate, unbiased realization of the underlying estimating function. We propose local inverse design by adaptive root-finding (LIDAR). Rather than stabilizing empirical power
  estimates on a fixed grid and then inverting the curve, LIDAR operates directly on the raw sequential outcome stream (a Bernoulli sequence for power targets, or a continuous process for
  assurance applications), updating the design target after each simulated replicate or parallel mini-batch. The name borrows from light detection and ranging (LiDAR), which constructs a
  topographical map from individual photon returns; analogously, LIDAR isolates the design target one simulated-trial return at a time.

  The methodology underpinning LIDAR draws on classical statistical theory. Noisy root-finding traces back to Robbins–Monro stochastic approximation \citep{Robbins1951Stochastic} and
  shares conceptual roots with sequential dose-finding protocols such as the continual reassessment method \citep{OQuigley1990Continual}. Because purely non-parametric binary stochastic
  approximation can exhibit poor finite-sample efficiency \citep{Joseph2004Efficient}, LIDAR concentrates its sampling intensity within the transition band surrounding the target power
  $\gamma$ by fitting a localized, low-dimensional monotone working model (a centered local logistic curve) to the accumulating sequence. This working model serves as a local
  parameterization of the function's root and slope, with updates driven by the most recent Bernoulli residual. Our sequential allocation variant (LIDAR-Active, \S\ref{sec:variants})
  selects each subsequent design point by minimizing a one-step $c$-optimal variance criterion for the root parameter under the local logistic likelihood. This builds on the classical
  sequential experimental design literature for percentile estimation \citep{Wu1985Efficient,Wu1988Percentile,FordTorsneyWu1992,YingWu1997Asymptotic}, with a persistent-excitation floor to
  preserve identifiability of the slope and curvature parameters.

  We unify this set of design objectives under a single stochastic estimating-equation framework driven by simulator output, accommodating all six targets without asserting uniform
  superiority over highly specialized methods. Within this framework, we develop LIDAR-Active, which pairs the recursive logistic working model with Polyak–Ruppert parameter averaging
  \citep{Polyak1992Acceleration} and sequential $c$-optimal sampling. Its passive counterpart, LIDAR-Averaged, provides a non-adaptive alternative for settings where sequential allocation
  is impractical. Each application addresses a distinct methodological challenge, from integer discretization for sample size determination, to scale degeneracy in continuous-metric
  assurance, to cost-convexity constraints along the power boundary. We also outline practical implementation strategies, including a two-anchor initialization routine, mini-batch
  configurations for parallel architectures, and a conservative uncertainty diagnostic for the averaged root estimate. We treat the raw, single-replicate Bernoulli rejection as the fundamental unit of observation, reusing a single estimating equation across disparate
  planning targets. LIDAR's core components are classical; in \S\ref{sec:discussion} we delineate what this synthesis adds beyond existing simulation-based planning toolkits.

  We benchmark LIDAR against three contemporary simulation-based design frameworks. The surrogate-modeling package \texttt{mlpwr} \citep{Zimmer2023Simulation,Zimmer2024Tutorial} fits and
  then inverts a global power surface. The Monte Carlo root-solver \texttt{Spower} \citep{Chalmers2024Solving} stabilizes empirical power at evaluated coordinates before executing a
  root-finding algorithm. The procedure \texttt{adsasi} \citep{Haviari2026Adsasi} applies an adaptive probit recursion optimized for sample size. The operational scope of these methods is
  uneven (a comprehensive comparison matrix is provided in the Supporting Information). All three compute sample size, and all but \texttt{adsasi} evaluate the minimum detectable
  difference; beyond these, coverage is limited: only \texttt{mlpwr} accommodates cost frontiers, only \texttt{Spower} handles compromise power, and expected power is natively supported
  only by \texttt{Spower} and \texttt{adsasi}. Continuous-metric assurance cannot be modeled natively by any external framework without an artificial binarization step. No existing planner
  covers all six targets; LIDAR unifies them within a single estimating-equation framework.

  The remainder of this paper is organized as follows. We first define the estimating-equation abstraction, specialize it to the six target design parameters, establish its convergence and
  uncertainty-quantification properties, and evaluate these algorithms across simulated benchmarks and applied biomedical design problems.

\section{Methods}
\label{sec:methods}

\subsection{The estimating-equation abstraction}
\label{sec:framework}

Let $x \in \calX \subset \mathbb{R}^d$ denote the design variable, and let $\bm{Y}_t$ denote the scalar or multivariate output of the simulator at step $t$. We define the true performance function $\pi(x)$ as the operating characteristic of the data-generating process targeted by the investigator: for the rejection-rate estimands $\pi(x) = \E[\bm{Y}_t \mid x]$, with $\bm{Y}_t$ the binary rejection indicator, whereas for the continuous-metric assurance specialization (Example~\ref{ex:assurance}) $\pi(x) = \Prb_x\{G(x) \ge \tau\}$ is a threshold-exceedance probability rather than a raw mean. The objective is to identify the design target $x^\star$ satisfying $\pi(x^\star) = \gamma$ for a user-specified level $\gamma \in (0, 1)$, or to locate a cost-minimizing design on the boundary $\pi(x) = \gamma$. Let $R_t = R(x_t) \in \{0, 1\}$ denote the binary rejection indicator from the $t$-th simulator call, and let $\calF_{t-1}$ denote the $\sigma$-algebra generated by the simulator history $\{(x_1, \bm{Y}_1), \ldots, (x_{t-1}, \bm{Y}_{t-1})\}$. Because the simulator output provides an unbiased, noisy observation of the root function, we have
\begin{equation}
\label{eq:unbiased_root_obs}
    \E[R_t - \gamma \mid \calF_{t-1}, x_t] = \pi(x_t) - \gamma = h(x_t).
\end{equation}
To unify these planning tasks, we introduce the Stochastic Estimating Equations (SEE) abstraction.

\begin{definition}[Stochastic Estimating Equations Abstraction]
\label{def:see}
An SEE instance is characterized by the 5-tuple $(\bm{x}_t, \bm{Y}_t, \btheta, \bm{S}, \psi)$, where:
\begin{enumerate}
    \item $\bm{x}_t \in \calX$ is the predictable simulation query chosen at step $t$.
    \item $\bm{Y}_t$ is the simulator output (e.g., a binary rejection indicator $R_t \in \{0, 1\}$ or a continuous performance metric $G_t \in \mathbb{R}$).
    \item $\btheta \in \Theta \subset \mathbb{R}^p$ is the parameter vector of a local working model, constrained to a compact, convex set $\Theta$.
    \item $\bm{S}(\bm{Y}_t, \bm{x}_t; \btheta)$ is an estimating score function whose conditional mean $\bm{H}(\btheta) = \E[\bm{S}(\bm{Y}_t, \bm{x}_t; \btheta)]$ drives the recursion to a unique pseudo-true parameter $\btheta^\dagger \in \operatorname{int}(\Theta)$.
    \item $\psi(\btheta): \Theta \to \calX$ is a target map that recovers the design target from the working-model parameters, satisfying the identification condition $\psi(\btheta^\dagger) = x^\star$. It is continuously differentiable in the continuous specializations. Where the user-scale target is discrete (the integer sample size of Example~\ref{ex:samplesize}) or constrained to a boundary (the cost frontier of Example~\ref{ex:cost}), the reported target applies a fixed post-processing step (an integer threshold crossing or an endpoint selection) to a continuously differentiable working-scale map.
\end{enumerate}
\end{definition}

The target map $\psi$ is a calibration device. For the scalar latent-root specializations (Examples~\ref{ex:mdd}, \ref{ex:samplesize}, and \ref{ex:expected}), $\psi$ returns the latent root $u^\star = (x^\star - L)/(U - L)$, which a fixed inverse normalization maps back to the user scale; here $\psi(\btheta^\dagger) = x^\star$ holds automatically under correct local specification of the working model. For the specializations with a nonlinear target map (Examples~\ref{ex:assurance}, \ref{ex:cost}, and \ref{ex:compromise}: assurance, cost frontier, and compromise power), $\psi(\btheta^\dagger) = x^\star$ is a structural calibration condition on the pseudo-true parameter rather than a consequence of the score alone.

Given the SEE tuple, LIDAR updates the working-model parameters by a projected stochastic-approximation recursion. From an initial $\btheta_1$, $\btheta_{t+1} = \proj_\Theta \{ \btheta_t + \eta_t \bm{S}(\bm{Y}_t, \bm{x}_t; \btheta_t) \}$, where $\proj_\Theta(\bm{v}) = \argmin_{\btheta \in \Theta} \|\btheta - \bm{v}\|_2$ is the Euclidean projection of $\bm{v}$ onto the compact, convex parameter set $\Theta$ (it returns the closest admissible parameter and so keeps the recursion inside $\Theta$), and $\eta_t > 0$ is a step-size sequence satisfying the Robbins--Monro conditions $\sum_t \eta_t = \infty$ and $\sum_t \eta_t^2 < \infty$.

For asymptotic efficiency, the reported estimate is a Polyak--Ruppert average of the recursion. For a burn-in period $T_b$,
\begin{equation}
\label{eq:polyak_average}
    \bar{\btheta}_T = \frac{1}{T - T_b} \sum_{t = T_b + 1}^T \btheta_t,
\end{equation}
and the final target estimate is $\widehat{x}_T$ on the user scale. In Examples \ref{ex:assurance}, \ref{ex:cost}, and \ref{ex:compromise} the target map already returns a user-scale value, so $\widehat{x}_T = \psi(\bar{\btheta}_T)$ directly (the threshold-crossing root, the cost-constrained $\arg\min$, and the compromise threshold $\tau$ on the test-statistic scale, respectively). In the scalar latent-root specializations (Examples \ref{ex:mdd}, \ref{ex:samplesize}, and \ref{ex:expected}) $\psi$ returns the latent root $\widehat{u}_T = \psi(\bar{\btheta}_T) \in [0, 1]$, and for a search interval $[L, U]$ with latent coordinate $u = (x - L)/(U - L)$ the user-scale estimate is recovered by the fixed inverse normalization $\widehat{x}_T = L + \widehat{u}_T(U - L)$.

\begin{table}[ht]
\centering
\footnotesize
\setlength{\tabcolsep}{4pt}
\renewcommand{\arraystretch}{1.3}
\caption{Specializations of the estimating-equation form, one row per Example. The simulator output is a binary rejection $R_t$ except in Example~3 (a continuous metric $G_t$) and Example~6 (a rejection pair $(R_{0t}, R_{1t})$). In the score column $p_t(\btheta)$ is the fitted power at query $t$ and $\bm{d}_\eta(u;\btheta)=\nabla_{\btheta}\eta(u;\btheta)$ is the logit-power gradient. The target-map column gives the reported user-scale target; for sample size (row~2) this is the integer threshold crossing applied to the differentiable working-scale root $\theta_1$, and for the cost frontier (row~4) the constrained $\arg\min$ on the fitted power boundary (cf.\ Definition~\ref{def:see}).}
\label{tab:see_instances}
\begin{tabularx}{\textwidth}{@{}l l l >{\raggedright\arraybackslash}X >{\raggedright\arraybackslash}X@{}}
\toprule
\textbf{Specialization} & \textbf{Query $\bm{x}_t$} & \textbf{Output $\bm{Y}_t$} & \textbf{Score $\bm{S}_t(\btheta)$} & \textbf{Target map $\psi(\btheta)$} \\
\midrule
1. MDD & $\delta_t$ & $R_t$ & $\{R_t - p_t(\btheta)\}\bm{d}_\eta(u_t; \btheta)$ & $\theta_1$ \\
2. Sample size & $\log n_t$ & $R_t$ & $\{R_t - p_t(\btheta)\}\bm{d}_\eta(u_t; \btheta)$ & $\min \{n : \widehat{\pi}_T(n) \ge \gamma\}$ \\
3. Assurance & $\log n_t$ & $G_t$ & Quasi-score~\eqref{eq:assurance_score} & Quantile root~\eqref{eq:assurance_root} \\
4. Cost frontier & $(n_t, J_t)$ & $R_t$ & $\{R_t - p_t(\btheta)\}\bm{z}(\bm{x}_t)$ & $\argmin_{\bm{x}} C(\bm{x})$ s.t.\ $\pi = \gamma$ \\
5. Expected power & $x_t$ & $R_t$ & $\{R_t - p_t(\btheta)\}\bm{d}_\eta(u_t; \btheta)$ & $\theta_1$ \\
6. Compromise & $\tau_t$ & $(R_{0t}, R_{1t})$ & Block score~\eqref{eq:compromise_score} & Threshold root~\eqref{eq:compromise_root_map} \\
\bottomrule
\end{tabularx}
\end{table}

\subsection{Specialization to planning estimands}
\label{sec:specializations}

We give six examples of the SEE form, one per planning target. They differ only in the query, simulator output, score, and target map, and each carries the issue specific to its case.

In trial-design language these six targets are: the minimum detectable effect at fixed $n$ (Example~\ref{ex:mdd}); the required sample size at fixed effect (Example~\ref{ex:samplesize}); prediction-model assurance, the development size at which a validation metric clears a clinical threshold with prescribed probability (Example~\ref{ex:assurance}); a cost-optimal design on the power boundary (Example~\ref{ex:cost}); expected power averaged over an effect-size prior (Example~\ref{ex:expected}); and compromise power, which selects a decision threshold balancing the two error rates rather than sizing the study (Example~\ref{ex:compromise}). The prediction-model assurance of Example~\ref{ex:assurance} is the probability that a developed model's validation metric exceeds a threshold, and it should not be confused with the prior-averaged assurance (predictive power) of the Bayesian trial-design literature, which here is the expected-power target of Example~\ref{ex:expected}. As a concrete orientation, the two-arm survival trial re-planned in Section~\ref{sec:application} is the required-sample-size target of Example~\ref{ex:samplesize}.

\begin{exa}[Minimum Detectable Difference]
\label{ex:mdd}
Suppose the study design is fixed except for the effect size $\delta \ge 0$. We seek the minimum detectable difference (MDD) $\delta^\star$ yielding target power $\gamma \in (0, 1)$ at significance level $\alpha$. At step $t$, the simulation returns a rejection indicator $R_t \sim \operatorname{Bernoulli}\{\pi(\delta_t)\}$, where $\pi(\delta)$ is the unknown true power curve. We normalize the search interval $[L, U]$ to the latent coordinate $u = (\delta - L)/(U - L) \in [0, 1]$.

We model the power curve locally using a root-centered monotone logistic working model $p(u; \btheta) = \expit\{\eta(u; \btheta)\}$, where $\expit(z)=(1+e^{-z})^{-1}$ and $\logit(p)=\log\{p/(1-p)\}$. The linear ($p=2$) or quadratic ($p=3$) logit-power function is:
\begin{align*}
    \eta_{\mathrm{lin}}(u; \btheta) &= \logit(\gamma) + \beta(u - \psi), \quad \btheta = (\psi, \log\beta)^\top, \\
    \eta_{\mathrm{quad}}(u; \btheta) &= \logit(\gamma) + \beta(u - \psi) + \kappa(u - \psi)^2, \quad \btheta = (\psi, \log\beta, \kappa)^\top,
\end{align*}
with $\beta = \exp(\theta_2) > 0$. The parameters are restricted to a compact, convex set $\Theta$ enforcing strict monotonicity. For the linear model, $\psi \in [\psi_L, \psi_U] \subset (0, 1)$ and $\log\beta \in [\log\varepsilon_\beta, \log B_\beta]$. For the quadratic model, strict monotonicity on $[0,1]$ is guaranteed by the curvature bound $|\kappa| < \frac{1}{2}\beta$. This bound implies that the secondary algebraic root $u_{\mathrm{sec}} = \psi - \beta/\kappa$ satisfies $|u_{\mathrm{sec}} - \psi| > 2$, placing it strictly outside $[0, 1]$ and ensuring a unique root at $u = \psi$ in the design domain. The projected recursion enforces this through a uniform curvature cap $|\kappa| \le K < \varepsilon_\beta/2 \le \beta/2$ on a compact convex box (Supporting Information, Lemma~1), which is transparently convex and implies the displayed monotonicity bound.

By construction, $\eta(\psi; \btheta) = \logit(\gamma)$ under both models, so the latent target map is the trivial projection $\psi(\btheta) = \theta_1$, with gradient $\nabla_{\btheta} \psi(\btheta) = \bm{e}_1$, where $\bm{e}_1 = (1, 0, \dots, 0)^\top$ denotes the first canonical basis vector. The score function is $\bm{S}_t(\btheta) = \{R_t - p_t(\btheta)\}\bm{d}_\eta(u_t; \btheta)$, where the gradient $\bm{d}_\eta(u; \btheta) = \nabla_{\btheta}\eta(u; \btheta)$ is:
\begin{align*}
    \bm{d}_{\eta,\mathrm{lin}} = \begin{pmatrix} -\beta \\ \beta(u - \psi) \end{pmatrix}, \quad \bm{d}_{\eta,\mathrm{quad}} = \begin{pmatrix} -\beta - 2\kappa(u - \psi) \\ \beta(u - \psi) \\ (u - \psi)^2 \end{pmatrix}.
\end{align*}
The parameter vector is updated via the projected stochastic-approximation recursion:
\begin{equation}
\label{eq:logistic_sgd_update}
    \btheta_{t+1} = \proj_\Theta \left\{ \btheta_t + \eta_t \bm{S}_t(\btheta_t) \right\}.
\end{equation}
The algorithmic variants of this recursion, and the canonical LIDAR-Active method, are collected in \S\ref{sec:variants}.
\end{exa}

\begin{exa}[Required Sample Size]
\label{ex:samplesize}
When planning a study, the primary design objective is often to identify the minimum sample size $n^\star$ to achieve a target power $\gamma$. The true design space is discrete, with $n \in \{n_{\min}, \dots, n_{\max}\}$. LIDAR resolves this by operating on a latent continuous log-scale coordinate $x = \log n$. At each step it proposes a continuous value $x_{t+1}$ on the log scale, but evaluates the simulator at the projected integer sample size $n(x_{t+1}) = \proj_{\{n_{\min}, \dots, n_{\max}\}} \{ \lceil \exp(x_{t+1}) \rceil \}$. The score function $\bm{S}_t(\btheta) = \{R_t - p_t(\btheta)\}\bm{d}_\eta(u_t; \btheta)$ utilizes the continuous coordinate, and duplicate integer evaluations are handled naturally as repeated Bernoulli trials. Because the target is discrete, the final sample size estimator $\widehat{n}_T$ is obtained by a threshold crossing of the final fitted monotone power curve:
\begin{align*}
    \widehat{n}_T = \min \{ n \in \{n_{\min}, \dots, n_{\max}\} : \widehat{\pi}_T(n) \ge \gamma \},
\end{align*}
where $\widehat{\pi}_T(n) = \expit\{\eta(u_{\log n}; \bar{\btheta}_T)\}$, with $u_{\log n} = (\log n - L)/(U - L) \in [0, 1]$.
\end{exa}

\begin{exa}[Clinical Prediction Model Assurance]
\label{ex:assurance}
In clinical prediction modeling, investigators plan the development sample size \citep{Riley2019Minimum,Riley2020Calculating} to meet an assurance criterion, ensuring that a validation performance metric $G_t \in \mathbb{R}$ (such as the C-statistic or calibration slope) developed on a development sample of size $n$ exceeds a clinical threshold $\tau$ with a given probability $\gamma$; simulation-based versions of this assurance calculation have recently appeared \citep{Olaniran2026Pmsims}. The true assurance function is $\pi(x) = \Prb_x\{G(x) \ge \tau\}$, where $x = \log n$. While binarizing the metric as $R_t = \I\{G_t \ge \tau\}$ is valid, it discards quantitative information about how far the model's performance is from the target. To improve efficiency, we assume a continuous heteroscedastic Gaussian working likelihood $G_t = m(x_t; \bm{\alpha}) + \sigma(x_t; \bm{\rho})\epsilon_t$ with $\epsilon_t \sim \mathcal{N}(0, 1)$, where $v(x_t; \bm{\rho}) = \log \sigma^2(x_t; \bm{\rho})$ is the log-variance and the parameter vector is $\btheta = (\bm{\alpha}^\top, \bm{\rho}^\top)^\top$. Under this working model, the quasi-score is:
\begin{equation}
\label{eq:assurance_score}
    \bm{S}_t(\btheta) = 
    \begin{pmatrix}
        e_t(\btheta) e^{-v(x_t; \bm{\rho})} \nabla_{\bm{\alpha}} m(x_t; \bm{\alpha}) \\
        \frac{1}{2} \{ e_t(\btheta)^2 e^{-v(x_t; \bm{\rho})} - 1 \} \nabla_{\bm{\rho}} v(x_t; \bm{\rho})
    \end{pmatrix},
\end{equation}
where $e_t(\btheta) = G_t - m(x_t; \bm{\alpha})$. The target map is the root of the Gaussian quantile equation:
\begin{equation}
\label{eq:assurance_root}
    \psi(\btheta) = \proj_{[L, U]} \left\{ \inf \{ x : m(x; \bm{\alpha}) - z_\gamma \sigma(x; \bm{\rho}) \ge \tau \} \right\},
\end{equation}
where $z_\gamma = \Phi^{-1}(\gamma)$. This specialization is subject to scale degeneracy. Under a rescaling $G_t \to k G_t$ the unpreconditioned mean-block score scales as $k^{-1}$ while the log-variance block is scale-invariant, so a naive update moves the mean parameters too slowly and locks the root at the boundary. Multiplying the mean block by $\sigma^2(x_t; \bm{\rho}_t)$ restores scale-equivariance, making the fitted mean, variance, and root invariant under joint rescaling of $G$ and $\tau$ (Supporting Information, \S1.5). Under local Gaussian calibration and matched query allocation, the continuous-metric root $\widehat{x}_{\mathrm{cont}}$ (the root of \eqref{eq:assurance_root}) is asymptotically more efficient than the binarized-outcome root $\widehat{x}_{\mathrm{bin}}$ (the scalar Bernoulli recursion applied to $R_t = \I\{G_t \ge \tau\}$), with variance ratio $\Var(\widehat{x}_{\mathrm{cont}})/\Var(\widehat{x}_{\mathrm{bin}}) = \phi(z_\gamma)^2/\{\gamma(1 - \gamma)\} \approx 0.49$ at $\gamma = 0.80$. This is a variance-known, location-only benchmark, and when the working variance is itself estimated the realized gain is smaller (Supporting Information, \S1.5). The assurance demonstrations of Sections~\ref{sec:sim:generality} and~\ref{sec:app:vignettes} use the model-free binarized rung (LIDAR-Direct on the indicator $\I\{G_t \ge \tau\}$), which stays reliable when the finite-sample metric is far from Gaussian. The continuous-metric estimator developed here is the efficiency-oriented alternative when the Gaussian working model holds.
\end{exa}

\begin{exa}[Multidimensional Cost-Efficiency]
\label{ex:cost}
In clustered or longitudinal studies, investigators must jointly optimize several design dimensions \citep{Raudenbush1997Organizational,Moerbeek2000Design}, such as the number of clusters $J$ and the number of subjects per cluster $n$. Let $\bm{x} = (n, J)^\top \in \calX \subset \mathbb{R}^2$ be the design vector, and $C(\bm{x})$ be a known cost function. The objective is to identify the design that minimizes cost subject to achieving target power:
\begin{align*}
    \psi(\btheta) = \argmin_{\bm{x} \in \calX} C(\bm{x}) \quad \text{s.t.} \quad \pi(\bm{x}; \btheta) = \gamma,
\end{align*}
where $\pi(\bm{x}; \btheta) = \expit\{\bm{z}(\bm{x})^\top \btheta\}$ is a multidimensional logistic working model with centered coordinates $\bm{z}(\bm{x}) = (1, \bm{x}^\top)^\top$, and the score is $\bm{S}_t(\btheta) = \{ R_t - p(\bm{x}_t; \btheta) \}\bm{z}(\bm{x}_t)$.

The implemented LIDAR-Frontier returns the closed-form interior minimizer for the convex-quadratic cost class, where an interior optimum exists (Section~\ref{sec:application}), and scans the endpoints of the feasible power segment for the bilinear cost class, whose boundary restriction has no interior minimum; a numerical interior solver for general convex costs is deferred to future work. This specialization raises two issues. The first is scale disparity. The coordinates $n \in [5, 200]$ and $J \in [2, 60]$ live on very different physical scales, which leaves the expected information matrix ill-conditioned, so LIDAR maps the design coordinates to standardized coordinates $\tilde{\bm{x}}_t \in [-1, 1]$ before each stochastic-approximation update, which restores conditioning. The second is cost-convexity along the power boundary. An interior cost-minimizer exists only when $C(\bm{x})$ is strictly convex on that boundary. For the standard bilinear trial cost $C(n, J) = c_1 nJ + c_2 J$, the one-dimensional boundary restriction obtained by eliminating $J$ is strictly concave under the natural sign convention $c_1, \beta_n, \beta_J > 0$ (cost and power both increasing in $n$ and $J$), so its cost-minimizing design lies at one of the two endpoints of the feasible segment, which LIDAR returns explicitly (Supporting Information, \S1.6). We require, as a calibration condition rather than a derived consequence, that the pseudo-true root $\psi(\btheta^\dagger) = \bm{x}^\star$ coincide with the true cost-optimal target. This holds under correct local specification of the boundary and is a diagnostic assumption under misspecification. The accompanying package solves the convex-quadratic class in closed form and applies the endpoint scan when a custom \texttt{cost\_fun} is supplied.
\end{exa}

\begin{exa}[Expected Power]
\label{ex:expected}
When planning a study, the exact effect size is often unknown, and investigators may wish to size the trial based on the expected power over a prior distribution $\vartheta \sim p(\vartheta)$ \citep{OHagan2005Assurance}:
\begin{align*}
    x^\star = \inf \{ x : \bar{\pi}(x) \ge \gamma \}, \quad \bar{\pi}(x) = \int \pi(x; \vartheta) p(\vartheta) \dd \vartheta.
\end{align*}
LIDAR solves this without grid integration. At each step $t$, we draw an effect size $\vartheta_t \sim p(\vartheta)$ and simulate a single trial $R_t \sim \operatorname{Bernoulli}\{\pi(x_t; \vartheta_t)\}$. Because $\E[R_t - \gamma \mid x_t] = \bar{\pi}(x_t) - \gamma$, the randomized single draw $R_t$ is an unbiased Bernoulli observation of the marginal power $\bar{\pi}(x_t)$, so $R_t - \gamma$ observes the expected-power root function directly. The logistic working-model score $\{R_t - p_t(\btheta)\}\bm{d}_\eta(u_t; \btheta)$ is the corresponding estimating score, with conditional mean $\{\bar{\pi}(x_t) - p_t(\btheta)\}\bm{d}_\eta(u_t; \btheta)$.
\end{exa}

\begin{exa}[Compromise Power]
\label{ex:compromise}
If the sample size is fixed, investigators may seek a decision threshold $\tau$ for the test statistic that balances the Type I error probability $\alpha(\tau) = \Prb_{H_0}(T \ge \tau)$ and the Type II error probability $\beta(\tau) = \Prb_{H_1}(T < \tau)$ according to a utility weight $q > 0$ \citep{Cohen1988Statistical,Faul2007Gpower}. The compromise root solves $\pi_1(\tau) - q \pi_0(\tau) = 0$, where $\pi_0(\tau) = \Prb_{H_0}(T \ge \tau)$ and $\pi_1(\tau) = \Prb_{H_1}(T < \tau)$.

At each step, LIDAR runs one null and one alternative simulation, returning indicators $R_{0t} = \I\{T_{0t} \ge \tau_t\}$ and $R_{1t} = \I\{T_{1t} < \tau_t\}$. We fit two parallel logistic working models $p_0(\tau_t; \btheta_0) = \expit(\beta_{00} - \beta_{01}\tau_t)$ and $p_1(\tau_t; \btheta_1) = \expit(\beta_{10} + \beta_{11}\tau_t)$, with the block-diagonal estimating score:
\begin{equation}
\label{eq:compromise_score}
    \bm{S}_t(\btheta_0, \btheta_1) = 
    \begin{pmatrix}
        \{ R_{0t} - p_0(\tau_t; \btheta_0) \} \bm{z}_t^{(0)} \\
        \{ R_{1t} - p_1(\tau_t; \btheta_1) \} \bm{z}_t^{(1)}
    \end{pmatrix},
\end{equation}
where $\bm{z}_t^{(0)} = (1, -\tau_t)^\top$ and $\bm{z}_t^{(1)} = (1, \tau_t)^\top$. The target map is the root of the error-balancing equation:
\begin{equation}
\label{eq:compromise_root_map}
    \psi(\btheta_0, \btheta_1) = \proj_{\mathcal{T}} \left\{ \inf \{ \tau : p_1(\tau; \btheta_1) - q p_0(\tau; \btheta_0) \ge 0 \} \right\}.
\end{equation}
\end{exa}

\subsection{Algorithmic variants}
\label{sec:variants}

The six specializations use the same five computational variants, distinguished by whether the update acts on the root or on the working-model parameters, whether the reported estimate is the last iterate or a Polyak--Ruppert average, and whether queries are chosen actively. We state them for the scalar root-centered model of Example~\ref{ex:mdd}, where the formulas are simplest, and the other scalar targets use the same updates after changing the simulator output and target map.
\begin{enumerate}
    \item \textbf{LIDAR-Direct (root-only, last iterate):} Updates the root directly on $[L, U]$ bypassing the working model:
    \begin{equation}
    \label{eq:direct_update}
        x_{t+1} = \proj_{[L, U]} \left\{ x_t - \eta_t (R_t - \gamma) \right\}.
    \end{equation}
    \item \textbf{LIDAR-Avg-RM (root-only, averaged):} Runs the same projected direct recursion \eqref{eq:direct_update} and reports the Polyak--Ruppert average $\widehat{x}_{T, \mathrm{AvgRM}} = (T - T_b)^{-1}\sum_{t = T_b + 1}^T x_t$. This is the direct-recursion analogue of Polyak--Ruppert averaging \citep{Polyak1992Acceleration,Ruppert1988Efficient}. Consistency follows from Proposition~\ref{prop:direct} and Ces\`aro convergence, provided $T - T_b \to \infty$. Including this variant isolates the contribution of parameter averaging from that of the working model.
    \item \textbf{LIDAR-Logistic (working-model, last iterate):} Runs the projected recursion \eqref{eq:logistic_sgd_update} and reports the current latent root $\widehat{u}_t = \psi(\btheta_t) = \theta_{t, 1}$, mapped to the user scale as $\widehat{x}_t = L + \widehat{u}_t(U - L)$.
    \item \textbf{LIDAR-Averaged (working-model, averaged):} Runs \eqref{eq:logistic_sgd_update} and reports the root of the Polyak--Ruppert averaged parameter $\bar{\btheta}_T$, namely $\widehat{x}_T^{\,\mathrm{avg}} = L + \bar{\theta}_{T, 1}(U - L)$. It is the strongest non-adaptive variant and the passive base for LIDAR-Active.
    \item \textbf{LIDAR-Active (averaged with $c$-optimal query selection):} Identical to LIDAR-Averaged except that, after an initial anchor phase, each subsequent query is chosen by minimizing the $c$-optimal variance criterion for the root parameter $\theta_1$ \citep{FordTorsneyWu1992,YingWu1997Asymptotic}:
    \begin{align*}
        u_{t+1} = \argmin_{u \in [0, 1],\, |u - \widehat{\psi}_t| \ge \varepsilon_c} \, \bm{e}_1^\top \{A_t + w(u; \btheta_t)\,\bm{d}_\eta(u; \btheta_t)\bm{d}_\eta(u; \btheta_t)^\top\}^{-1} \bm{e}_1,
    \end{align*}
    where $w(u; \btheta) = p(u; \btheta)\{1 - p(u; \btheta)\}$, $\widehat{\psi}_t = \psi(\btheta_t)$, and $A_t = \sum_{i=1}^t w(u_i; \btheta_i)\,\bm{d}_\eta(u_i; \btheta_i)\bm{d}_\eta(u_i; \btheta_i)^\top$ is the accumulated expected information of the working model ($\bm{d}_\eta$ is replaced by the score-covariate vector of Example~\ref{ex:cost} or the Gaussian information block of Example~\ref{ex:assurance} in the multidimensional and continuous-metric specializations). The exclusion band $\varepsilon_c > 0$ prevents candidate queries from collapsing onto the current root estimate; consistency of LIDAR-Active still requires Assumption~\ref{assump:excitation}, including sufficient distinct support for curvature identification when $p = 3$. The active rule changes only where simulations are placed, not the target being estimated, so LIDAR-Active shares the design root of the passive variants. It is the canonical method proposed and evaluated in this paper.
\end{enumerate}

\subsection{Convergence and regularity conditions}
\label{sec:theory}

The main convergence claims are stated here for the scalar Bernoulli root-centered model (Example~\ref{ex:mdd}), to which the sample-size and expected-power specializations reduce; proofs are in the Supporting Information. The assurance, cost-frontier, and compromise specializations use nonlinear target maps and require their own calibration conditions (Section~\ref{sec:framework}), and are not covered by these propositions.

\begin{assumption}[Monotone inverse-power target]
\label{assump:monotone}
The power function $\pi(x)$ is continuous and nondecreasing on $[L,U]$, and there exists a unique $x^\star\in(L,U)$ satisfying $\pi(x^\star)=\gamma$. In a neighborhood of $x^\star$, $\pi$ is continuously differentiable with $\pi'(x^\star)>0$. We further impose the global separation condition $\inf_{x\in[L,U]:\,|x-x^\star|\ge\varepsilon}(x-x^\star)\{\pi(x)-\gamma\}>0$ for every $\varepsilon>0$, which the consistency proof of Proposition~\ref{prop:direct} uses directly and which holds in particular whenever $\pi$ is strictly increasing on $[L,U]$.
\end{assumption}

\begin{assumption}[Simulation noise]
\label{assump:noise}
For adaptively chosen $x_t$, the simulation outcome satisfies $R_t\mid \calF_{t-1},x_t\sim\operatorname{Bernoulli}\{\pi(x_t)\}$. Failures and warnings are recorded. Attempted simulations count against the budget; when failures are excluded from updates, the resulting missingness mechanism is assumed to be noninformative in a neighborhood of $x^\star$ or is handled by a user-specified sensitivity analysis.
\end{assumption}

\begin{assumption}[Step sizes and projection]
\label{assump:steps}
The step-size sequence $\eta_t$ satisfies the Robbins--Monro conditions $\sum_t \eta_t=\infty$ and $\sum_t \eta_t^2<\infty$, for both the direct stochastic-approximation recursion and the logistic recursion. All iterates are projected onto compact sets with $x\in[L,U]$ and parameters restricted to $\Theta$.
\end{assumption}

\begin{assumption}[Persistent local excitation]
\label{assump:excitation}
For model-assisted methods, the realized adaptive design is \emph{persistently exciting}: there exist constants $\eta_1>0$ and $T_0<\infty$ such that the rate-scaled local information matrix has minimum eigenvalue at least $\eta_1$ almost surely for all $T\ge T_0$, and the conditional score covariance converges to a finite positive-definite limit. This may be achieved through random local perturbations $c_tZ_t$ with $c_t\downarrow0$ slowly enough, or through mini-batches containing at least two (or three, for quadratic) distinct local support points. For LIDAR-Active it is promoted by a fixed-width exclusion floor around the current root estimate in the c-optimal candidate set; this floor is an implementation device, and that the greedy c-optimal rule itself generates persistent excitation is assumed here rather than proved (Supporting Information, \S3.2).
\end{assumption}

\begin{proposition}[Consistency of LIDAR-Direct]
\label{prop:direct}
Under Assumptions \ref{assump:monotone}--\ref{assump:steps}, the projected direct recursion \eqref{eq:direct_update} converges almost surely to $x^\star$.
\end{proposition}

\noindent The argument is the standard Robbins--Monro proof for a monotone root, using \eqref{eq:unbiased_root_obs}, the sign condition $(x-x^\star)\{\pi(x)-\gamma\}>0$ away from the root, square-summable step-size noise, and projection to a compact interval \citep{Robbins1951Stochastic,Lai2003Stochastic}.

\begin{proposition}[Consistency of LIDAR-Logistic]
\label{prop:logistic}
Suppose Assumptions \ref{assump:monotone}--\ref{assump:excitation} hold, and in addition: (i) the realized adaptive design measure converges almost surely to a nonrandom static limiting design; (ii) the predictable adaptive-design bias satisfies the Kushner--Clark condition \citep{KushnerClark1978Stochastic} stated in the Supporting Information; and (iii) the limiting expected log-likelihood criterion has an isolated, locally unique maximizer at a pseudo-true parameter $\btheta^\dagger$ whose latent root map satisfies $\psi(\btheta^\dagger)=u^\star=(x^\star-L)/(U-L)$, as guaranteed by the local correct-specification or residual-curvature condition of the Supporting Information. Then, for recursions initialized in (or eventually entering) the local basin of attraction of $\btheta^\dagger$, the recursive logistic root estimator $\widehat{x}_t = L + \psi(\btheta_t)(U-L)$ satisfies $\widehat{x}_t \cp x^\star$; the Supporting Information establishes almost-sure convergence under these conditions, of which the stated convergence in probability is a consequence, and the convergence is local to that basin rather than global.
\end{proposition}

\noindent The proof treats \eqref{eq:logistic_sgd_update} as projected stochastic approximation for the expected Bernoulli log-likelihood along the limiting local design distribution. Persistent excitation ensures local identification of slope and intercept, while the pseudo-true root condition connects parameter convergence to inverse-power convergence. Primitive sufficient conditions for hypotheses (i)--(iii) are a vanishing perturbation schedule $c_t\downarrow0$ under persistent excitation (Assumption~\ref{assump:excitation}), which stabilizes the limiting design measure and bounds the adaptive-design bias, together with the monotonicity bound $|\kappa|<\tfrac{1}{2}\beta$ that renders the criterion locally strictly concave at $\btheta^\dagger$. Under LIDAR-Active the queries are chosen by feedback from the current estimate, so the existence of a static limiting design distribution and the Kushner--Clark bias condition are assumptions here, not consequences of the greedy $c$-optimal rule.

\begin{proposition}[Stabilization by parameter averaging]
\label{prop:averaged}
Under the conditions of Proposition \ref{prop:logistic}, the parameter-averaged iterate $\bar\btheta_T$ in \eqref{eq:polyak_average} satisfies $\bar\btheta_T \cp \btheta^\dagger$; as for Proposition~\ref{prop:logistic}, the Supporting Information establishes the stronger almost-sure convergence, of which this is a consequence. For the scalar root-centered specialization, the averaged latent root estimator $\widehat{u}_T^{\,\mathrm{avg}} = \proj_{[0,1]}\{\psi(\bar\btheta_T)\}$ is consistent for the latent target $u^\star = \psi(\btheta^\dagger)$, and the user-scale averaged root estimator $\widehat{x}_T^{\,\mathrm{avg}} = L + \widehat{u}_T^{\,\mathrm{avg}}(U - L)$ is consistent for $x^\star$.
\end{proposition}

\noindent This statement records the Polyak--Ruppert principle for consistency only; averaging the stochastic-approximation trajectory dampens late-stage oscillations \citep{Ruppert1988Efficient,Polyak1992Acceleration}. A rigorous asymptotic-normality statement under predictable adaptive designs requires a martingale-array central limit theorem \citep{Pelletier1998Weak}; in particular, the default shrinking-perturbation schedule does not literally satisfy the rate conditions of that result. We therefore report finite-sample Monte Carlo variability of $\widehat{x}_T^{\,\mathrm{avg}}$ rather than a closed-form Gaussian limit; the Supporting Information contains the formal statement of the open clause.

When using the quadratic working model ($p=3$), the monotonicity bound $|\kappa| < \frac{1}{2}\beta$ ensures the parameter space $\Theta$ excludes any secondary roots from $[0, 1]$. Under 3-support persistent excitation (Assumption~\ref{assump:excitation}), the expected log-likelihood remains locally strictly concave at the pseudo-true parameter $\btheta^\dagger$, establishing convergence of the quadratic parameters and the root projection.

\subsection{Uncertainty quantification}
\label{sec:uq}

For approximate uncertainty reporting we use the Polyak--Juditsky variance of the averaged root rather than the working-model M-estimator sandwich (Supporting Information, \S3.1). The reported estimate is the Polyak--Ruppert average of a stochastic-approximation recursion, whose asymptotic variance under standard step-size conditions, independent of the gain constant, is the Polyak--Juditsky object \citep{Polyak1992Acceleration,Ruppert1988Efficient}
\begin{equation}
    \Var(\bar{x}_T) \;\approx\; \frac{\gamma(1-\gamma)}{m_T\,\pi'(x^\star)^2},
    \label{eq:pj_var}
\end{equation}
with $\gamma(1-\gamma)$ the per-step Bernoulli variance at the root, $\pi'(x^\star)$ the slope of the true power curve there, and $m_T$ the post-burn-in averaged count. We estimate $\pi'(x^\star)$ from a local fit near the final root and substitute a one-sided lower Wald bound for the slope, so the reported variance is an intended upper bound on \eqref{eq:pj_var}. This interval is an exploratory planning diagnostic, not a confidence interval with nominal coverage. No central limit theorem is available for the averaged estimator under the default adaptive design (\S\ref{sec:discussion}), and the slope bound has no established coverage guarantee under adaptive sampling. On the smooth calibration scenarios, where the reference root is known precisely, it over-covers as a conservative diagnostic should (Supporting Information), and a full coverage study across the benchmark is left to future work. For protocol- or regulatory-facing use we recommend an independent final validation simulation at the selected design, reported with its Monte Carlo standard error.

For sample size, uncertainty is reported on the log scale and translated to integer intervals by exponentiation. Because $\widehat n_T$ is a threshold crossing of a fitted monotone curve, interval estimation should be interpreted cautiously when the final fitted power curve is flat near $\gamma$. Automatic differentiation is not required for the linear or quadratic root-centered models, whose gradients are trivial, but becomes useful for richer nonparametric working models such as monotone splines, where implicit differentiation can compute derivatives of the root map without finite-differencing the simulator itself \citep{Blondel2022Efficient}. The simulator returns a discontinuous Bernoulli rejection indicator, and LIDAR does not require differentiating through that simulation mechanism.

\subsection{Practical implementation and extensions}
\label{sec:implementation}

A practical implementation must choose anchors, a local perturbation schedule for persistent excitation, mini-batching for parallel hardware, and a failure policy.

LIDAR initializes from one-replicate anchor evaluations that give a minimal design with direction and scale. For the linear working model ($p=2$), LIDAR uses a two-anchor layout at $x_1 = L + \frac{1}{4}(U - L)$ and $x_2 = L + \frac{3}{4}(U - L)$. For the quadratic working model ($p=3$), identifying three parameters requires at least three distinct support points. LIDAR defaults to a three-anchor layout at $\{0.25, 0.50, 0.75\}$ on the latent scale. Endpoint anchors may also be used when the bounds are scientifically meaningful and the target is believed to be well bracketed. For sample size, $L = \log(n_{\min})$ and $U = \log(n_{\max})$, so the anchors correspond to multiplicative spacing in $n$. These anchors are not intended to estimate stable power at either point; each receives one Bernoulli simulation outcome.

Perturbations improve slope identification by keeping observations from concentrating at a single point: $x_{t+1} = \proj_{[L, U]} \{ \widehat{x}_{t+1} + c_{t+1} Z_{t+1} \}$, where $Z_{t+1}$ has mean zero and nonzero variance, for example a Rademacher random variable, and $c_t \downarrow 0$ slowly.

Strictly sequential updates are convenient for theory, but large simulation studies run on clusters or parallel workstations, so LIDAR also admits mini-batch updates. At batch $k$, choose $b_k$ design values $x_{k1}, \dots, x_{kb_k}$ near the current estimate, evaluate the simulator in parallel, and observe $R_{k1}, \dots, R_{kb_k}$. The logistic score update becomes:
\begin{align*}
    \btheta_{k+1} = \proj_\Theta \left\{ \btheta_k + \eta_k \frac{1}{b_k} \sum_{j=1}^{b_k} \{ R_{kj} - p(x_{kj}; \btheta_k) \}\bm{d}_\eta(u_{kj}; \btheta_k) \right\}.
\end{align*}
The budget remains the total number of simulated analyses, $T = \sum_k b_k$. Mini-batching trades statistical adaptivity for wall-clock efficiency; it does not change the accounting of model fits. A fully sequential LIDAR run is less parallelizable than an embarrassingly-parallel grid, in which all replicates run at once. Mini-batching recovers most of that parallelism by evaluating $b_k$ analyses concurrently per update, and because the per-replicate model fit dominates the evaluation overhead in our benchmark (Section~\ref{sec:sim:cost}), a modest batch size retains the accuracy advantage at cluster-scale throughput.

Two further refinements, neither used in the benchmark, are available as extensions: a nonparametric local-fit working model (local linear or local quadratic) in place of the global parametric model, and asymmetric perturbation radii for highly asymmetric power curves. Both are detailed in the Supporting Information (\S3.4), including the active-learning connection for level-set estimation \citep{Gotovos2013Active}.

The benchmark uses fixed defaults rather than per-scenario tuning. The operative levers are the simulation budget $T$, the burn-in fraction for Polyak--Ruppert averaging, the perturbation scale $c_t$, the c-optimal exclusion band $\varepsilon_c$, and the choice of linear versus quadratic working model. The package ships a default for each. The linear working model is the default, with the quadratic model preferred when the power curve is visibly asymmetric on the logit scale (the item-response scenarios; Supporting Information). Because the reported accuracy uses these untuned defaults, it reflects what a user obtains without scenario-specific calibration.

Non-converging or erroring analyses are recorded and counted against the budget. How a failed fit enters the update is a documented choice: treat it as a non-rejection ($R_t = 0$, the conservative option), exclude it under the noninformative-missingness clause of Assumption~\ref{assump:noise} with a sensitivity analysis, or model failure as a separate outcome. The appropriate policy is application-dependent, and the package exposes it as an argument. As a default we recommend treating analysis non-convergence as a non-rejection, which is conservative for power, while reserving exclusion-with-sensitivity for invalid simulated data and the separate-outcome treatment for failures that are themselves clinically meaningful.

The author conceived the LIDAR method, derived its theory, designed and carried out the simulation study and the applied analyses, and wrote the manuscript. The accompanying \texttt{lidar} package and the analysis code that produced these results were developed with the assistance of generative AI: the author used Anthropic's Claude, through the Claude Code assistant, as a tool for implementing and debugging the simulation harness, scoring routines, and figures, and for copy-editing prose, in each case under the author's direction. The author reviewed, verified, and revised all resulting text and code, and takes full responsibility for the content of the article.

\section{Simulation study}
\label{sec:simulations}

We evaluate LIDAR in a unified benchmark of $13$ data-generating scenarios, each posed as both a minimum-detectable-difference target at fixed sample size and a required-sample-size target at fixed effect, replicated across three simulation budgets. The study fixes a single accuracy metric against a high-precision reference and asks two questions. First, does the proposed estimator recover the design target more accurately than established simulation-based competitors? Second, are the working-model and averaging components that distinguish it each doing work?

\subsection{Simulation design}
\label{sec:sim:design}

The scenarios span one-sample $t$ and one-way ANOVA tests, binary and count generalized linear models, item-response models, mediation, ranking, and correlated-data designs including cluster-randomized, stepped-wedge, longitudinal, and survival analyses, each fitting its planned analysis model once per simulated trial. Full data-generating specifications are given in the Supporting Information. We cross these scenarios with both targets, two working-model lanes, and three budgets, giving $156$ design settings replicated $100$ times each (Table~\ref{tab:sim_design}).

Every scenario is evaluated at target power $\gamma=0.80$ and level $\alpha=0.01$, fixed across the study for comparability; the applied designs of Section~\ref{sec:application} use their protocol levels (for example $\alpha=0.05$), and the method is unchanged by the choice of level. Every method receives the same search interval $[L,U]$ in each setting, chosen wide enough to bracket the target with margin, so that interval choice does not advantage any method. The reference design value is a fine-grid isotonic estimate of the $\gamma$-crossing computed at far higher precision than any method's budget, and accuracy is the relative mean absolute error $\mathrm{rel\text{-}MAE}=\E|\widehat{x}-x^\star|/|x^\star|$. LIDAR-Active and its passive base LIDAR-Averaged are compared against the three external planners of the coverage matrix (Supporting Information), with the three intermediate LIDAR variants of Section~\ref{sec:variants} reserved for the component analysis below. Item-response truth is held to a lower precision than the other scenarios and its settings carry that caveat.

This benchmark exercises the minimum-detectable-difference and required-sample-size targets, the two with the broadest comparator coverage. The required sample size is targeted by all three external planners, and the minimum detectable difference by all but \texttt{adsasi}, which has no map to it (Supporting Information). The remaining four specializations of Section~\ref{sec:specializations} (assurance, cost-frontier, expected-power, and compromise-power) admit only a partial comparison, because for several of them no competing planner targets the estimand directly. We report LIDAR against its nearest available comparator on each in Section~\ref{sec:sim:generality}, and demonstrate three of the six on real designs in Section~\ref{sec:application}.

\subsection{Accuracy}
\label{sec:sim:accuracy}

LIDAR-Active attains the lowest mean relative MAE of any method on the benchmark, $\relActive\%$, with LIDAR-Averaged a statistical near-tie at $\relAvg\%$ and the external competitors trailing at $\relMlpwr\%$ (\texttt{mlpwr}), $\relAdsasi\%$ (\texttt{adsasi}, sample-size settings only), and $\relSpower\%$ (\texttt{Spower}). LIDAR methods return an estimate in every replicate, whereas \texttt{mlpwr} fails (returning no usable estimate, through non-convergence or an inadmissible design) on $\mlpwrMddFailPct\%$ of minimum-detectable-difference replicates and \texttt{adsasi} is structurally inapplicable to that target (Table~\ref{tab:leaderboard}). Averaged over each scenario's targets and budgets, LIDAR-Active has a lower mean relative MAE than the best external competitor in all $\scenAllN$ scenarios.

\begin{table}[ht]
\centering
\caption{The simulation study: factorial design and per-method leaderboard.}
\label{tab:simstudy}
\begin{subtable}{\linewidth}
\centering
\caption{Factorial design: $13\times2\times2\times3=156$ settings, each replicated $100$ times.}
\label{tab:sim_design}
\begin{tabular}{llc}
\toprule
Factor & Levels & Count \\
\midrule
Scenario & data-generating processes (Supporting Information, \S4) & 13 \\
Target & minimum detectable difference, required sample size & 2 \\
Working-model lane & linear, quadratic & 2 \\
Budget $T$ & $500$, $1000$, $2000$ simulated analyses & 3 \\
Replicates & independent runs per setting & 100 \\
\bottomrule
\end{tabular}
\end{subtable}

\vspace{1em}

\begin{subtable}{\linewidth}
\centering
\small
\setlength{\tabcolsep}{5pt}
\caption{Leaderboard stratified by target ($\gamma=0.80$, available-case): mean relative MAE, the share of replicates returning a usable estimate, and median wall-clock time per replicate. \texttt{adsasi} targets the sample size only and has no minimum-detectable-difference map, so its MDD cells are empty.}
\label{tab:leaderboard}
\begin{tabular}{l rrr rrr}
\toprule
 & \multicolumn{3}{c}{MDD target} & \multicolumn{3}{c}{Sample-size target} \\
\cmidrule(lr){2-4}\cmidrule(lr){5-7}
Method & rel-MAE (\%) & Avail.\ (\%) & Time (s) & rel-MAE (\%) & Avail.\ (\%) & Time (s) \\
\midrule
LIDAR-Active & 1.34 & 100.0 & 25.2 & 2.78 & 100.0 & 23.6 \\
LIDAR-Averaged & 1.46 & 100.0 & 25.0 & 2.75 & 100.0 & 24.2 \\
\texttt{mlpwr} & 2.00 & 92.7 & 31.7 & 3.09 & 100.0 & 33.2 \\
\texttt{adsasi} & --- & --- & --- & 2.81 & 100.0 & 23.5 \\
\texttt{Spower} & 3.22 & 100.0 & 45.9 & 5.55 & 100.0 & 38.3 \\
\bottomrule
\end{tabular}

\end{subtable}
\end{table}

\begin{figure}[t]
\centering
\includegraphics[width=0.92\textwidth]{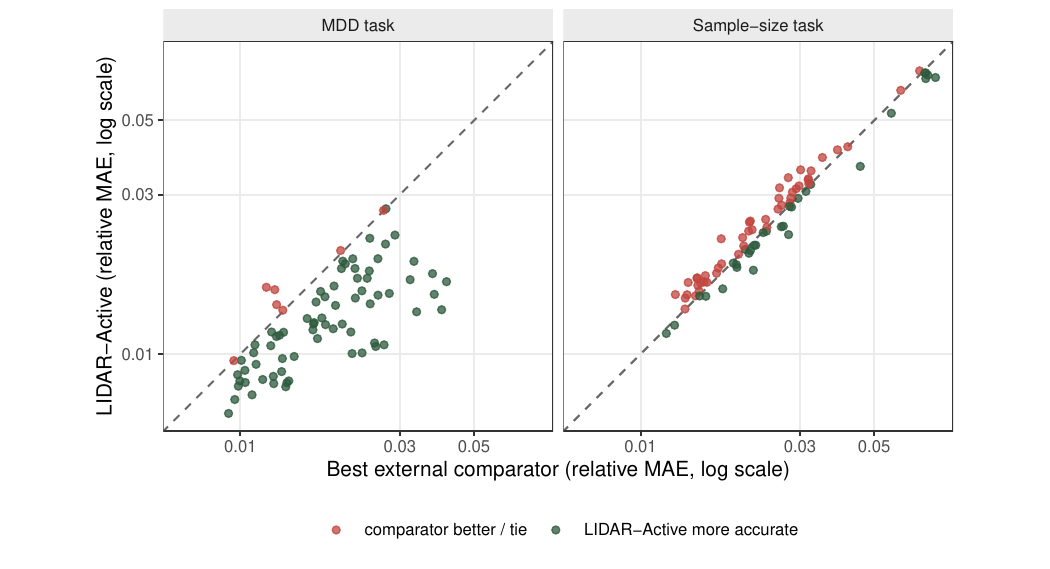}
\caption{Per-setting accuracy: LIDAR-Active relative MAE against the best applicable external comparator, by target, on log scales. Points below the dashed identity line are settings in which LIDAR-Active is more accurate.}
\label{fig:diagonal}
\end{figure}

The pooled win rate masks a sharp asymmetry between the two targets (Table~\ref{tab:leaderboard}). LIDAR-Active is more accurate than every applicable external comparator in $\canonMddWins$ of $\canonMddN$ minimum-detectable-difference settings ($\canonMddPct\%$) but in $\canonSsWins$ of $\canonSsN$ sample-size settings ($\canonSsPct\%$). The asymmetry arises because on the minimum-detectable-difference target the strongest external competitor, the adaptive procedure \texttt{adsasi}, is structurally inapplicable, whereas on the sample-size target it is a genuine competitor. Where LIDAR-Active does not win a sample-size setting the deficit is small: the median shortfall relative to the best competitor is $\ssShortMedianPct\%$ of its relative MAE, and $\ssShortWithinTenPct\%$ of these settings are within $10\%$, so the sample-size result is co-competitiveness with a specialized baseline rather than a deficit (Figure~\ref{fig:diagonal}). Each method struggles more on the sample-size target, and some of that is intrinsic. The truth is integer-valued and the power curve is flatter in $n$ near the crossing than the effect-size curve is in $\delta$, so the final integer threshold-crossing estimator is more sensitive to small working-model error than on the minimum-detectable-difference target. Against the two non-adaptive competitors LIDAR-Active is the stronger method overall, strictly more accurate than \texttt{Spower} in all $\activeBeatsSpower$ settings and more accurate than \texttt{mlpwr} in $\activeBeatsMlpwr$. No external comparator is both applicable and consistently best across both targets: \texttt{adsasi} has no minimum-detectable-difference map, and the non-adaptive planners are less accurate on both, so LIDAR-Active is the only method that is at or near the best on each of the two targets.

\begin{figure}[t]
\centering
\includegraphics[width=\textwidth]{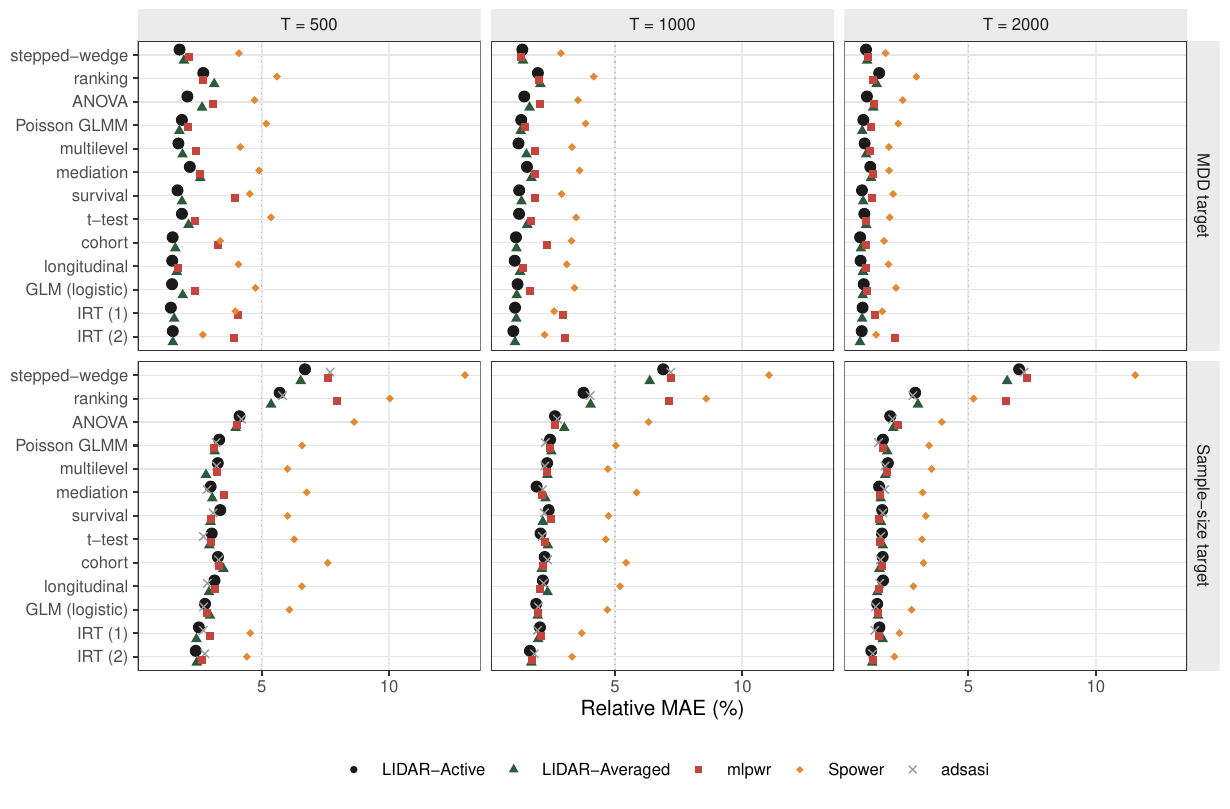}
\caption{Per-scenario accuracy across budgets. Relative MAE (per cent) by scenario and method for the two targets at each budget $T$, averaged over working-model lanes; scenarios are ordered by LIDAR-Active difficulty, points further left are more accurate, and the dotted line marks $5\%$. \texttt{adsasi} is absent from the minimum-detectable-difference panels, having no map to that target.}
\label{fig:heatmap}
\end{figure}

Disaggregating to every scenario shows the pattern holds across design problems rather than resting on a favourable average (Figure~\ref{fig:heatmap}): LIDAR-Active or LIDAR-Averaged is the most accurate in nearly every minimum-detectable-difference row and is competitive on the sample-size target, and the designs that are hard for every method (ranking and stepped-wedge sample size at the smallest budget) remain visible per scenario rather than averaged away.

\subsection{Validation against analytic values}
\label{sec:sim:analytic}

Because every accuracy comparison above is made against a simulated reference rather than a known quantity, we first check that the reference itself is correct where an analytic value exists. For the one-sample $t$-test the high-precision level-set reference agrees with the \texttt{power.t.test} value to under one percent on both targets (the detectable effect at $n=200$ and the required sample size), and LIDAR-Active in turn reproduces both to under one percent (Supporting Information). The simulation truth is anchored to a closed form rather than merely asserted. We omit the ANOVA closed form on purpose: its scenario draws group means at random rather than fixing them, so the textbook fixed-effects formula and the simulation target are different estimands and an agreement check would be meaningless. Most of the remaining scenarios have no closed form at all, which is precisely the setting in which simulation-based planning is needed; the survival design is anchored separately against the Schoenfeld event count in the application of Section~\ref{sec:application}.

\begin{figure}[t]
\centering
\includegraphics[width=\textwidth]{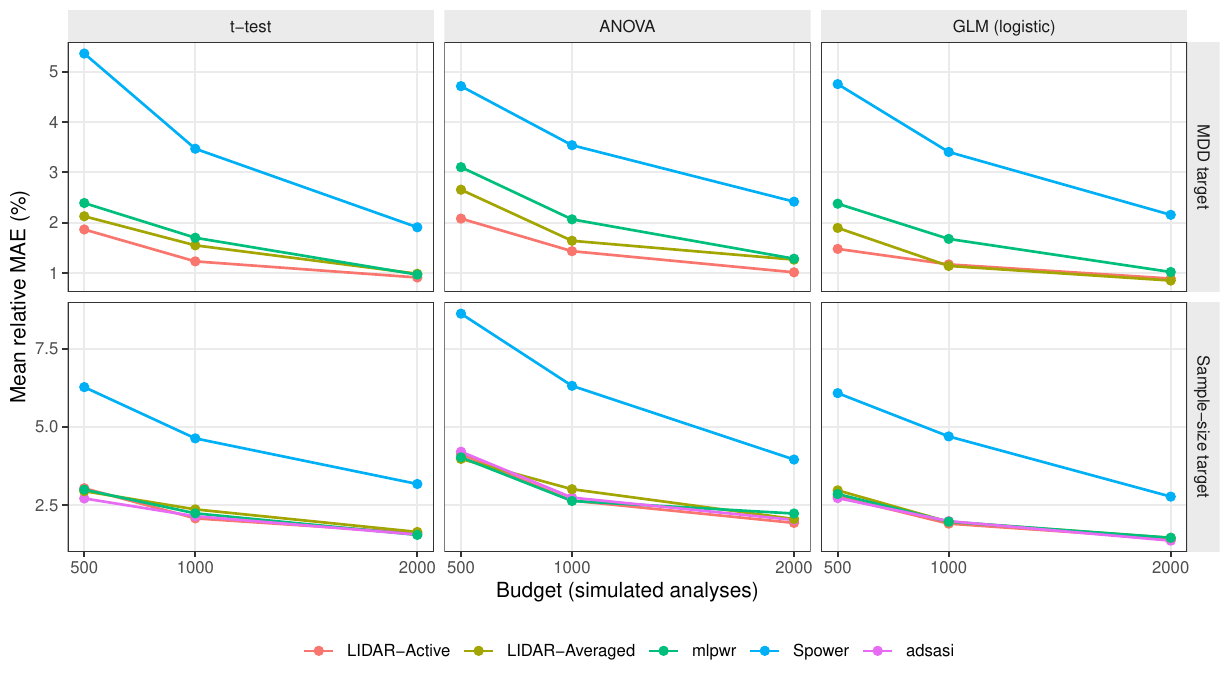}
\caption{Calibration on the smooth scenarios. Mean relative MAE against simulation budget for the $t$-test, ANOVA, and GLM scenarios, by target; \texttt{adsasi} is absent from the minimum-detectable-difference panels because it has no map to that target.}
\label{fig:calibration}
\end{figure}

On these smooth calibration scenarios accuracy improves with budget and differences among methods are small (Figure~\ref{fig:calibration}), as expected where the power curve is smooth, with the proposed methods at or below the competitors at every budget. The harder correlated-data and item-response scenarios, where the methods separate, are shown in full in Figure~\ref{fig:heatmap}.

\subsection{Component contributions}
\label{sec:sim:ablation}

The two ideas that distinguish LIDAR-Active from a direct root recursion are Polyak--Ruppert averaging and the logistic working model, and the benchmark lets us isolate each (Table~\ref{tab:ablation}). Averaging is decisive for the working-model update: its last-iterate form is the weakest variant at $4.25\%$, while its averaged form, LIDAR-Averaged, is the second best at $2.11\%$. For the root-only update the two forms are statistically indistinguishable at this replicate count ($2.45\%$ without averaging, $2.50\%$ with), and we do not interpret their ordering. The working model therefore reduces error only in combination with averaging. Adding $c$-optimal active querying to the averaged working model gives a further small gain, from $2.11\%$ to $2.06\%$. The active query rule changes only where simulations are placed, not the target being estimated, so the gain is one of efficiency at fixed budget rather than a different estimand. Most of LIDAR-Active's accuracy therefore comes from the recursive working model and Polyak--Ruppert averaging rather than from the active rule, and LIDAR-Averaged is a close non-adaptive substitute when adaptive querying is operationally inconvenient.

\begin{table}[ht]
\centering
\caption{Component contributions across the five LIDAR variants, by update rule and reported estimate.}
\label{tab:ablation}

\begin{tabular}{lllr}
\toprule
Variant & Update rule & Reported estimate & Mean rel. MAE (\%)\\
\midrule
LIDAR-Direct & Root (RM) & Last iterate & 2.45\\
LIDAR-Avg-RM & Root (RM) & PR average & 2.50\\
LIDAR-Logistic & Working model & Last iterate & 4.25\\
LIDAR-Averaged & Working model & PR average & 2.11\\
LIDAR-Active & Working model & PR average + active query & 2.06\\
\bottomrule
\end{tabular}

\end{table}

\subsection{Computational cost}
\label{sec:sim:cost}

\begin{figure}[t]
\centering
\includegraphics[width=0.7\textwidth]{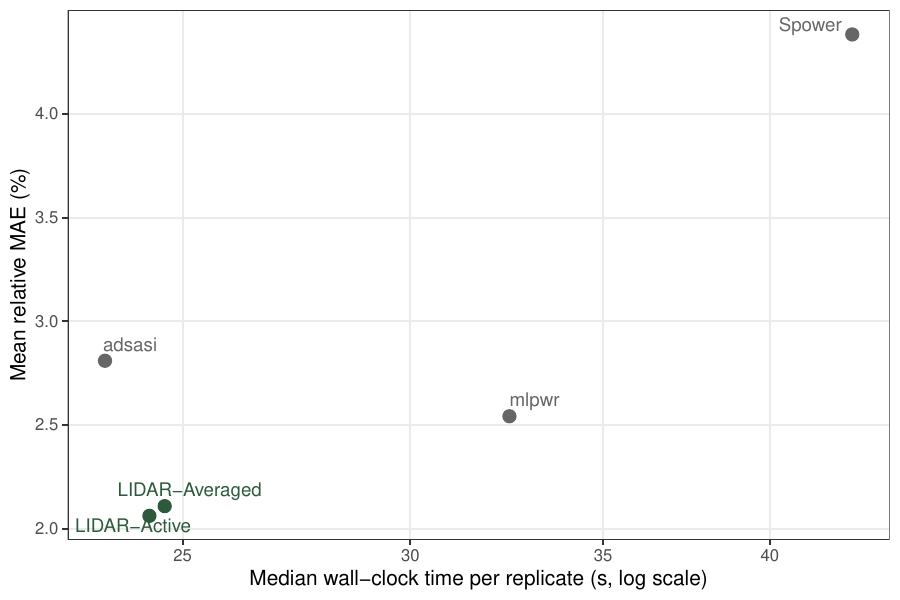}
\caption{Accuracy against computational cost. Mean relative MAE versus median wall-clock time per replicate (log scale) for each method; darker points denote LIDAR variants. Lower and to the left is better.}
\label{fig:efficiency}
\end{figure}

The proposed methods have similar or lower run times at comparable error (Figure~\ref{fig:efficiency}). LIDAR methods take about $24$ seconds per replicate at the median, against $33$ for \texttt{mlpwr} and $43$ for \texttt{Spower}. \texttt{adsasi} is fast, but only on the sample-size target it is built for, where LIDAR-Active matches its median time at a lower mean error (Table~\ref{tab:leaderboard}). Because every method here pays the same per-replicate model-fitting cost, the time differences reflect each method's evaluation overhead rather than the simulation itself.

\subsection{Generality across the six estimands}
\label{sec:sim:generality}

The two main simulation targets are the only ones every competitor can attempt; the remaining four have no dedicated solver in most existing tools (Supporting Information). For those four estimands we evaluated one scenario each at the largest budget against LIDAR's nearest available comparator (Supporting Information). Continuous-metric assurance, the development size at which a validation area under the ROC curve (AUC) clears a fixed threshold with probability $\gamma$, shows the largest gain. The model-free LIDAR-Direct rung reaches $\genAssuranceLidar\%$ relative MAE against $\genAssuranceExt\%$ for the nearest comparator forced onto the binarized metric. The remaining rows sit at or near their comparators, except the bilinear cost frontier, a labelled stress case in which the local working model is less accurate than the comparator (Supporting Information). These rows establish applicability, not accuracy, and the cost-frontier and compromise-power rows in particular are exploratory and should be verified by high-precision simulation before use.

\section{Application}
\label{sec:application}

We re-plan a published phase III trial from its simulation model. CCTG IND.227 \citep{Chu2023Pembrolizumab} compared pembrolizumab plus chemotherapy against chemotherapy alone for advanced pleural mesothelioma, with overall survival as the primary endpoint. Its protocol powered the comparison to detect a hazard ratio of $0.70$, a control median survival of $16$ months against a treatment median of $22.9$ months, with $90\%$ power at a two-sided $0.05$ level, requiring $334$ deaths accrued over $440$ patients randomized one to one. We treat each simulated trial as a single log-rank test under a two-arm exponential proportional-hazards model, with administrative censoring calibrated so that the realized event fraction matches the trial's. Accrual and dropout are not modelled separately, so the recovered size is an event-count and proportional-hazards-power calibration rather than a full operational replication of the protocol. LIDAR-Active, run on this simulation with the sample size as the target, recovers a required size of $436$ patients and $333$ events, against the protocol's $440$ and $334$ and the Schoenfeld closed form \citep{Schoenfeld1983Sample} of $433$ and $330$, all agreeing to about one percent (Table~\ref{tab:application}).

\begin{table}[ht]
\centering
\caption{Applied demonstrations on real designs: a proportional-hazards re-plan and three designs with no usable closed form.}
\label{tab:appcombined}
\begin{subtable}{\linewidth}
\centering
\caption{Re-planning IND.227: planned events and total sample size from the trial protocol, the Schoenfeld closed form, and LIDAR-Active.}
\label{tab:application}

\begin{tabular}{lrr}
\toprule
Source & Events & Total $N$\\
\midrule
Trial (IND.227 SAP) & 334 & 440\\
Schoenfeld closed form & 330 & 433\\
LIDAR-Active (simulation) & 333 & 436\\
\bottomrule
\end{tabular}

\end{subtable}

\vspace{1em}

\begin{subtable}{\linewidth}
\centering
\caption{Three applied design problems, one per general estimand. Relative MAE is taken against a high-precision simulated reference at a budget of $2000$ analyses; for the delayed-effect survival design the contrast is the power a proportional-hazards size actually delivers.}
\label{tab:app}

\begin{tabular}{llrl}
\toprule
Application & LIDAR & rel.\ MAE (\%) & Standard tool\\
\midrule
A. Delayed-effect survival (NPH) & LIDAR-Active & 2.1 & PH size gives 64\% power\\
B. CRT cost-optimal design & LIDAR-Frontier & 5.6 & \texttt{mlpwr} 27\% feasible\\
C. CPM assurance (GUSTO-I) & LIDAR-Direct & 1.7 & \texttt{Spower}/\texttt{adsasi} 6--10$\times$ off\\
\bottomrule
\end{tabular}

\end{subtable}
\end{table}

\begin{figure}[t]
\centering
\includegraphics[width=0.72\textwidth]{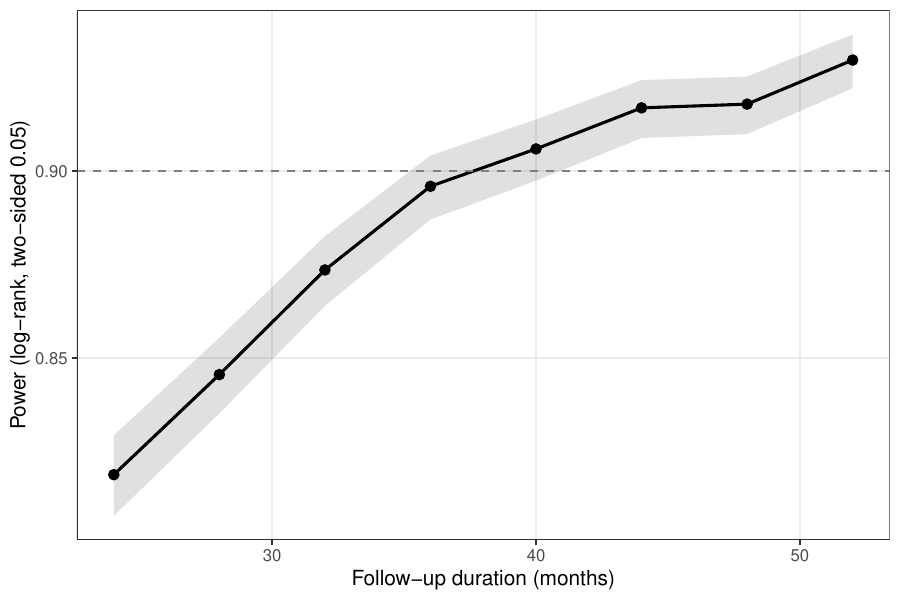}
\caption{Re-planning IND.227, follow-up sensitivity. Simulated log-rank power (two-sided $0.05$) against follow-up duration at the planned size of $440$ and a hazard ratio of $0.70$, with Wilson $95\%$ intervals over $5000$ replicates per point.}
\label{fig:application}
\end{figure}

Recovering the planned size is a calibration check, not a claim of advantage over the Schoenfeld formula, which is exact under proportional hazards. Simulation also returns an operating characteristic the closed form does not, namely power as a function of follow-up duration at fixed sample size (Figure~\ref{fig:application}). Holding the randomized size at $440$, power crosses the $90\%$ target near the design's follow-up and falls toward $0.82$ as follow-up is curtailed and fewer deaths accrue. A trialist facing uncertain accrual or a fixed analysis date reads the cost of a shorter trial off this curve.

\subsection{Three designs with no usable closed form}
\label{sec:app:vignettes}

The IND.227 re-plan assumed proportional hazards, the regime in which the Schoenfeld formula is exact and the simulation only confirms it. Three further design problems show the opposite case, where a closed form is absent or invalid and the design must be sized by simulation. Each exercises a different one of the general estimands of Section~\ref{sec:specializations} on a real design rather than a synthetic scenario (Table~\ref{tab:app}).

Return to IND.227, but suppose the immunotherapy benefit is delayed rather than immediate, as checkpoint-inhibitor effects often are. The arms are indistinguishable for the first four months, after which the hazard ratio drops to $0.65$; the control median is $16$ months, with administrative censoring at $24$ months of follow-up and accrual not modelled separately. Sizing the trial from that ratio in the usual proportional-hazards formula asks for $\appSchoenfeldN$ patients, but that design delivers only $\appSchoenfeldPower\%$ power against the delayed alternative rather than the planned $90\%$, because the formula credits the full hazard reduction to a window in which the arms are identical. Simulating the log-rank test under the delayed-effect design, LIDAR-Active estimates the size that restores $90\%$ power, a high-precision reference of $\appSurvivalTruthN$, to within $\appLidarSurvival\%$. How far the closed form falls short depends on how it is used: sizing at the late hazard ratio under-sizes by $\appUndersizeFactor\times$, and even a more careful design at the average cumulative-hazard ratio under-sizes by $\appUndersizeFactorAvg\times$. We do not claim superiority to specialist non-proportional-hazards methods such as a weighted log-rank test or a Lakatos piecewise design. Here one simulation-based estimator sizes the trial directly when proportional-hazards sizing at the late hazard ratio is inappropriate for the delayed-effect alternative, and returns the follow-up operating characteristic with it.

The cost-frontier example is a cluster-randomized trial with a continuous outcome, an intraclass correlation of $0.02$, and a standardized effect of $0.30$. We model per-subject and per-cluster costs that grow super-linearly, capturing diseconomies of scale such as recruitment bottlenecks within a cluster and coordination overhead across many clusters; the planner then chooses the number of clusters and the cluster size that reach $80\%$ power at least cost. Unlike the bilinear trial cost of Section~\ref{sec:sim:generality}, whose optimum sits at a corner of the design box, a strictly convex cost admits an interior optimum, the regime in which a frontier solver earns its keep. The target is the cheapest design on the power contour, a two-dimensional inverse problem that no tabulated formula returns. LIDAR-Frontier recovers it to within $\appLidarFrontier\%$ of the enumerated optimum. The endpoint-optimum argument of the Supporting Information applies to the bilinear case only; here the reported optimum rests on exhaustive enumeration and a high-precision power check rather than on that result. The surrogate planner \texttt{mlpwr} attains a slightly smaller cost error, $\appMlpwrFrontier\%$, but at lower feasibility, the fraction of returned designs that actually meet the $80\%$ power target under a high-precision check: its proposed designs meet the target only $\appFrontierFeasMlpwr$ of the time, against $\appFrontierFeasLidar$ for LIDAR, and it takes about $\appFrontierSpeedup$ times as long. Neither tool is yet reliable enough here for unsupervised use; LIDAR meets the target in only $\appFrontierFeasLidar$ of runs, but that is roughly twice as often as \texttt{mlpwr}, and on a real design the feasibility of the returned point is what matters. Any returned cost-frontier design must therefore be verified with a high-precision power check (several thousand replicates) before it is adopted.

The assurance example uses the GUSTO-I cohort of patients with acute myocardial infarction \citep{GUSTO1993}, distributed in de-identified form through the Vanderbilt Biostatistics data repository (see Data Availability). We ask for the development sample size at which a refit logistic model for thirty-day mortality attains a validation AUC of at least $0.78$ with probability $0.80$. The finite-sample distribution of a multivariable AUC has no closed form, and the estimand is not the smooth parametric power surface the off-the-shelf sequential planners are built for. Because it thresholds a continuous metric, the per-replicate signal is the indicator $\I\{\mathrm{AUC}\ge 0.78\}$. Forced onto that non-smooth endpoint, \texttt{Spower} and \texttt{adsasi} fall outside their design scope and return sizes $\appAssuranceSpower\times$ and $\appAssuranceAdsasi\times$ the reference, a scope mismatch rather than a like-for-like accuracy loss. The LIDAR-Direct rung inverts the indicator directly, without a working model, and recovers the reference size of $\appAssuranceTruthN$ to within $\appLidarAssurance\%$.

In each example, the target has no usable closed form and no off-the-shelf planner transfers directly.

\section{Discussion}
\label{sec:discussion}

We proposed LIDAR, a recursive stochastic-approximation method for simulation-based study design. Each simulated analysis contributes one noisy observation of the target root (a Bernoulli rejection, or a continuous metric for assurance), and the estimator updates the design value directly, without estimating power on a fixed grid. The same estimating-equation form covers minimum-detectable-difference, sample-size, assurance, cost-frontier, expected-power, and compromise-power targets as scalar or low-dimensional inverse root-finding problems. LIDAR-Active combines a local monotone logistic working model, Polyak--Ruppert averaging, and a one-step $c$-optimal query rule, and LIDAR-Averaged is the non-adaptive alternative, which trails it only marginally ($\relAvg\%$ versus $\relActive\%$) and is our recommended default when adaptive querying is inconvenient.

Most existing planners update the design only after estimating power at evaluated design values. Grid simulation does this at many fixed points, surrogate methods estimate a broader power surface than a scalar inverse target needs, and stochastic root-solvers such as ProBABLI \citep{Chalmers2024Solving} stabilize empirical power at evaluated points before root-solving. LIDAR instead updates from the raw simulator output, without stabilizing power at any single point. The closest adaptive percentile-finder, the probit procedure \texttt{adsasi}, targets sample size only and has no minimum-detectable-difference or continuous-metric map, whereas LIDAR reaches both within the same estimating-equation form, and \texttt{mlpwr} fits a global surrogate where LIDAR fits only a local working model. LIDAR-Active connects this approach to classical sequential $c$-optimal design for percentile estimation \citep{Wu1985Efficient,FordTorsneyWu1992,YingWu1997Asymptotic}, operating recursively rather than on a fully evaluated batch. LIDAR addresses fixed-design planning before a study begins, not adaptive redesign during a trial.

Several limitations are open methodological problems requiring new theory. The local logistic working model may be misspecified, in which case convergence is to a pseudo-true root and finite-sample behavior depends on how well the model approximates the power curve near the target. Active query selection relies on persistent excitation, which the exclusion band promotes but does not prove. And no central limit theorem is available for the LIDAR-Averaged estimator under the default shrinking-perturbation schedule \citep{Pelletier1998Weak}, so the Polyak--Juditsky interval of \S\ref{sec:uq} is a conservative planning diagnostic, not a calibrated confidence interval, and a full coverage study across the simulation scenarios is left to future work.

Other choices reflect the current implementation, not methodological gaps. Sample-size estimation is discrete and may produce duplicate evaluations; the threshold-crossing rule needs care when the fitted power curve is flat near $\gamma$. Failed fits count against the budget but may be treated as missing, non-rejections, or separate outcomes depending on the setting.

Future work will develop monotone spline and local quadratic extensions, information-based query rules, and formal uncertainty intervals for averaged root trajectories. The accompanying R package \texttt{lidar} implements all six targets, and future releases will add \texttt{future}-based mini-batch evaluation and additional diagnostic outputs.

\section*{Funding}
This research received no specific grant from any funding agency in the public, commercial, or not-for-profit sectors.

\section*{Conflict of Interest}
The author declares no conflict of interest.

\section*{Ethics Statement}
This study required no ethical approval. The benchmark scenarios are fully synthetic. The clinical prediction-model example uses the publicly available, de-identified GUSTO-I cohort, and the trial re-planning example uses only design parameters published in the cited protocol; no individual patient data were accessed and no human-subjects research was conducted by the author.

\section*{Data Availability Statement}
The benchmark scenarios in this article are fully synthetic and are produced by the accompanying simulation code; their data-generating processes are specified in the Supporting Information. The clinical prediction-model example uses the publicly available GUSTO-I cohort from the Vanderbilt Biostatistics data repository (\url{https://hbiostat.org/data/}; dataset \texttt{gusto}, retrievable in R via \texttt{Hmisc::getHdata(gusto)}). The IND.227 design parameters are taken from the cited trial publication.\citep{Chu2023Pembrolizumab} The R package \texttt{lidar} implementing LIDAR, together with the full simulation and analysis code (the benchmark scenarios and run harness) that reproduces the results reported in this article, is publicly available at \url{https://github.com/tomchen00/lidar}.

\section*{Author Contributions}
T.C. is the sole author and was responsible for conceptualization, methodology, software, formal analysis, investigation, writing of the original draft, and review and editing.

\bibliographystyle{wileyNJD-AMA}
\bibliography{lidar_references}

\end{document}